\documentclass[11pt]{article}

\usepackage[T1]{fontenc}
\usepackage{lmodern}
\usepackage[a4paper,margin=1in]{geometry}
\usepackage{microtype}
\usepackage{amsmath,amssymb,amsthm}
\usepackage{graphicx}
\usepackage{xcolor}
\usepackage[numbers,sort&compress]{natbib}
\usepackage{environ}
\usepackage{fancyhdr}

\usepackage[colorlinks,allcolors=blue!50!black]{hyperref}

\newtheorem{proposition}{Proposition}
\date{}

\makeatletter
\newif\if@arxivfirstauthor \@arxivfirstauthortrue
\def\arxiv@authors{}
\renewcommand{\author}[1]{%
  \if@arxivfirstauthor\g@addto@macro\arxiv@authors{#1}\@arxivfirstauthorfalse
  \else\g@addto@macro\arxiv@authors{\and #1}\fi}
\newcommand{\affiliation}[1]{\g@addto@macro\arxiv@authors{\\ #1}}
\newcommand{\department}[1]{#1\\}
\newcommand{\institution}[1]{#1}
\newcommand{\city}[1]{\unskip, #1}
\newcommand{\country}[1]{\unskip, #1}
\newcommand{\email}[1]{\g@addto@macro\arxiv@authors{\\ \texttt{#1}}}

\let\arxiv@stdabstract\abstract
\let\arxiv@stdendabstract\endabstract
\def\arxiv@abstract{}
\RenewEnviron{abstract}{\global\let\arxiv@abstract\BODY}
\def\arxiv@keywords{}
\newcommand{\keywords}[1]{\gdef\arxiv@keywords{#1}}
\newcommand{\ccsdesc}[2][]{}
\newcommand{\Description}[1]{}

\let\arxiv@maketitle\maketitle
\renewcommand{\maketitle}{%
  \expandafter\def\expandafter\@author\expandafter{\arxiv@authors}%
  \arxiv@maketitle
  \arxiv@stdabstract\arxiv@abstract
  \par\medskip\noindent\textbf{Keywords:} \arxiv@keywords
  \arxiv@stdendabstract}
\makeatother

\usepackage{balance}
\usepackage{booktabs}
\usepackage{cleveref}
\usepackage{xurl}
\usepackage{tikz}
\usetikzlibrary{arrows.meta}
\crefname{section}{Section}{Sections}
\Crefname{section}{Section}{Sections}
\crefname{equation}{Eq.}{Eqs.}
\Crefname{equation}{Eq.}{Eqs.}
\crefname{figure}{Figure}{Figures}
\crefname{table}{Table}{Tables}
\crefname{proposition}{Proposition}{Propositions}

  \newenvironment{supptable}{\begin{table*}[t]}{\end{table*}}
  \newcommand{\suppfigwidth}{0.55\linewidth}
  \crefname{appendix}{Appendix}{Appendices}
  \crefname{theorem}{Proposition}{Propositions}
  \AtBeginDocument{\fancypagestyle{firstpagestyle}{\fancyhf{}}}
  \newcommand{\suppsec}[2]{\cref{#1}}
  \newcommand{\suppprop}[2]{\cref{#1}}

\graphicspath{{figs/}}

\title{AI and the Erosion of Self-Selection as a Social Norm in Science}

\author{Yuhui Fang}
\affiliation{
  \department{Department of Data Science and Artificial Intelligence}
  \institution{Monash University}
  \city{Melbourne}
  \country{Australia}}

\author{Toby Handfield}
\affiliation{
  \department{SOPHIS}
  \institution{Monash University}
  \city{Melbourne}
  \country{Australia}}

\author{Julian Garc\'ia}
\affiliation{
  \department{Department of Data Science and Artificial Intelligence}
  \institution{Monash University}
  \city{Melbourne}
  \country{Australia}}
\email{julian.garcia@monash.edu}

\begin{abstract}
How technology affects a community depends on the social norms it inherits, and these in turn affect what technology can do.
In science, a critical social norm is author self-selection: the shared restraint by which authors withhold work that does not merit review, keeping submission volume tied to genuine effort.
AI is, above all, a generative technology: it generates candidate work faster than peer review can assess it.
In the context of this asymmetry, self-selection is key to a healthy peer-review ecosystem.
We use an agent-based model, analysed with evolutionary game theory, to ask whether authors keep self-selecting as generation cheapens while review stays limited and imperfect, and whether directing AI at review can hold the norm in place.
We find that self-selection holds only while the level of AI use in manuscript production stays below a threshold, past which submitting bad papers has a positive expected payoff and the norm gives way to indiscriminate submission.
The loss shows hysteresis: we prove that indiscriminate submission, once reached, stays stable well below the threshold that triggered it, so self-selection returns only if AI in manuscript production falls far below that threshold.
Directing AI at review to close the generation--verification gap does little to undo the loss: we prove that added review capacity raises the threshold only up to a cap, because capacity does not supply the accuracy that decides whether bad papers are published.
In an illustrative comparison, neither added review throughput alone nor maximal review accuracy alone preserves the norm across the modelled range; preservation requires both, with accuracy correcting most of AI's loss.
Technology and the norms it inherits shape each other, and so should be designed together: AI that outruns the institutions sustaining scientific trust can erode them beyond what more AI can repair.
\end{abstract}

\ccsdesc[500]{Computing methodologies~Multi-agent systems}
\ccsdesc[300]{Computing methodologies~Agent / discrete models}

\keywords{Social norms; norm collapse; agent-based modelling; evolutionary game theory; peer review; generative AI}

\begin{document}

\pagestyle{fancy}
\fancyhead{}

\maketitle

\section{Introduction}
\label{sec:intro}

AI now generates candidate scientific work faster than peer review can check it \citep{binz2025should,gartenberg2026more}, and when it produces flawed work, the flaws are hard to detect \citep{Walters2023,Sadasivan2023,Krishna2023}.
Submissions were already outgrowing the reviewer pool before generative AI \citep{kovanis2016global,hochberg2009tragedy}, and reviewer time does not grow with submission volume \citep{Horta2024}.
What this asymmetry does to science is not fixed by the technology alone: it depends on the social norms the technology inherits, and those norms in turn shape what the technology can do.
One such norm, we suggest, is author self-selection --- the shared restraint by which authors withhold work that does not merit review, keeping submission volume tied to genuine effort.
We treat it as a self-enforcing norm, in which withholding bad papers is a best response for an author only when enough others also withhold theirs, because their restraint keeps submissions few enough for most bad papers to be reviewed.
We ask what cheap AI generation does to this norm, and whether directing AI at review can hold it in place.
We also ask how a change in the agents' environment can dissolve such a norm.

When nearly all authors withhold bad papers, nearly every submission is reviewed and most bad papers are rejected, so the payoff to submitting weak work is negative.
Once enough authors submit indiscriminately, review overflows, bad papers may pass cursory evaluations, and the payoff to submitting weak work becomes positive.
We model AI (LLM) use, as having three effects on these dynamics: raising the volume of papers, raising review capacity and degrading review accuracy.
Two parameters, the levels of AI use in writing and in reviewing, produce these effects (\cref{sec:model}).
Past a level of AI use in writing that we call the collapse threshold, the payoff to submitting bad papers is positive even when nearly all authors keep their bad papers out of the review system.
In this scenario, the cycle that sustains self-selection can no longer hold.
We study this norm in an agent-based model, in which authors decide whether to submit bad papers and review has limited capacity and imperfect accuracy.
Authors imitate the submission strategies of peers with higher payoffs \citep{Weibull1995}.
We then use evolutionary game theory to explain the outcomes of the agent-based model in the large-population limit.
Our contributions are the following.
\begin{itemize}
  \item We show where the collapse threshold lies when every submission is reviewed, and that review-side AI cannot raise the threshold once that point has been crossed (\cref{sec:results-plane,sec:results-coverage}).
  \item We show that the loss is self-sustaining.
  Indiscriminate submission, once reached, remains stable well below the threshold that triggered it; so the norm returns only if writing-side AI falls far below that threshold (\cref{sec:results-collapse}; \cref{fig:hysteresis}).
  The order in which a community adopts AI for writing and AI for review therefore decides whether self-selection survives.
  \item  We show that review-side AI must improve accuracy as well as capacity to preserve the norm (\cref{sec:results-accuracy}).
\end{itemize}

\section{Related work}
\label{sec:related}

Normative multiagent systems treat norms as shared expectations that regulate the behaviour of autonomous agents \citep{boella2006introduction}.
One line of this work studies how a convention emerges among agents that start without one, through repeated local interaction \citep{shoham1997emergence} or, closest to our model, social learning \citep{sen2007emergence,airiau2014emergence,xu2019bottomup,savarimuthu2011norm,morrismartin2019norm}.
These studies simulate artificial agents. 
Our agents, on the other hand, are human authors who also learn socially, by imitating the submission strategies of peers with higher payoffs.
We are interested in how a social convention already in place is lost when the agents' environment changes.
We use convention in the sense of \citet{sugden1986economics} and \citet{young1993evolution}: behaviours that are a best response for each agent only when enough others follow \citep{Skyrms2004}.
In this sense, a social norm is a self-enforcing equilibrium that persists without sanctions \citep{young2015evolution}.

Outside multiagent systems, economists, game theorists, or more generally social scientists, have studied how an established norm can be replaced by another.
A norm persists when deviation is punished or simply lowers the deviator's payoff \citep{axelrod1986evolutionary,kandori1992social}.
In threshold models it falls once a critical mass of agents has deviated\citep{Granovetter1978}.
In our model, every author faces the same payoffs, thus the critical mass comes from congestion rather than from differences between authors. 
Each  submission adds to the load on a shared review capacity and makes bad papers more likely to be accepted.
Past the collapse threshold, withholding bad papers is no longer a best response even when every other author withholds, so the shift needs no critical mass.
We find the threshold by inspecting the balance between the cost of submitting  and the reward expected from a bad paper that gets accepted.
We show that AI directed at review cannot move this threshold once every submission is reviewed.

Peer review has been modelled as a strategic system, with authors' and reviewers' incentives shaping what gets published \citep{thurner2011peerreview,tiokhin2021honest,zhang2022systemlevel,feliciani2019scoping,righi_miracle_2017}.
Incentive accounts explain authors' restraint through each author's private costs and rewards, with submission acting as a costly signal of quality \citep{Spence1973,tiokhin2021honest,Zollman2024}, whereas we treat that restraint as a self-enforcing norm.
A related line of work models how competition for priority makes scientists trade the quality of their work against the risk of being scooped \citep{bobtcheff2017researcher,tiokhin2021competition,hill2025race}, whereas we model whether to withhold bad papers at all.
Computational work on peer review mostly designs the review side.
It assigns reviewers, aggregates scores and corrects for bias \citep{shah2022challenges}, and builds mechanisms that stop reviewers from manipulating outcomes \citep{xu2019strategyproof}.
Recent studies ask whether large language models can review, and find their feedback useful to authors \citep{Liang2024NEJM} and their recommendations useful for editorial triage but no substitute for reviewers \citep{Patel2026}.
Two recent models come closest to ours.
\citet{You2026verification} model how venue scores come apart from truth as claims outpace verification capacity, taking authors' submission behaviour as given.
\citet{Zollman2024} model self-selection alongside review accuracy, but vary what the journal rewards and include neither the technological shock of AI nor population dynamics.
Neither treats self-selection as a state a community can lose, even though noisier review is known to draw in weaker work that feeds back as further load \citep{adda2024grantmaking,bergstrom2026screening}.
Reviewers never see the work an author withholds, so a model of review alone cannot capture what happens to self-selection.
In our model the pool of submissions depends on what authors choose to submit, so we can ask whether the loss of self-selection reverses and whether review-side AI can prevent it.

\section{The agent-based model}
\label{sec:model}

Authors already exercise a filter by withholding work they do not deem worthy of peer review.
This self-selection, while a cheap first filter on submission volume, is completely voluntary.
Peer review constitutes a second filter that applies to every submission, but a reviewer can read only so many papers and bad papers are sometimes accepted.
These two filters interact.
Each bad paper an author submits adds to the load on review, making the peer review process noisier and potentially increasing the expected reward from submitting bad papers.
We set up our model to investigate whether this feedback undoes self-selection as AI use makes papers cheaper to produce.

\subsection{Authors and their strategies}

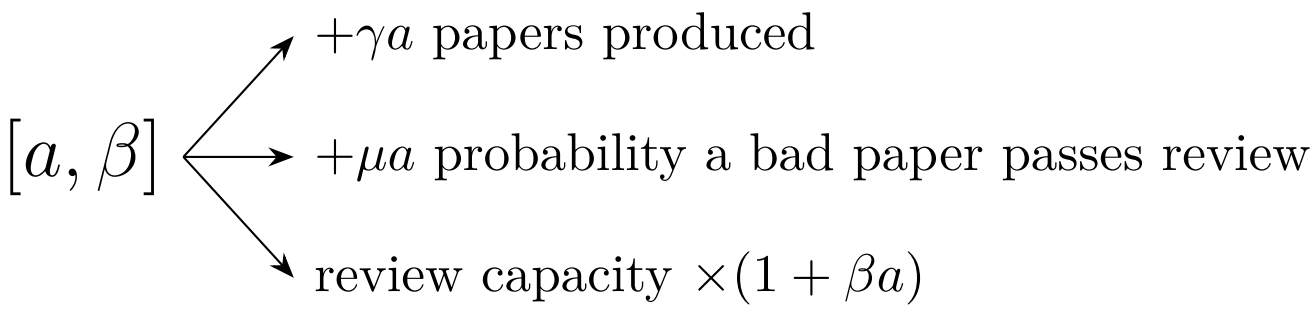
\begin{figure}[t]
  \centering
  \begin{tikzpicture}[>=Stealth, every node/.style={font=\small}, eff/.style={anchor=west}]
    \node[font=\Large] (s) at (0,0) {$[a,\beta]$};
    \node[eff] (e1) at (1.4,0.8)  {$+\gamma a$ papers produced};
    \node[eff] (e2) at (1.4,0)    {$+\mu a$ probability a bad paper passes review};
    \node[eff] (e3) at (1.4,-0.8) {review capacity $\times(1+\beta a)$};
    \foreach \e in {e1,e2,e3} \draw[->] (s.east) -- (\e.west);
  \end{tikzpicture}
  \caption{\textbf{The three effects of AI in the model.}
    The levels of AI use in writing, $a$, and in reviewing, $\beta$, raise the number of papers each author produces, raise the rate at which a reviewed bad paper passes, and scale review capacity.}
  \label{fig:schematic}
  \Description{The pair a, beta with three arrows to papers produced, the bad-paper pass probability, and review capacity.}
\end{figure}

A population of $N$ authors plays a sequence of rounds.
In each round an author drafts a paper, which is good with probability $\alpha$ and bad otherwise, and sees its quality before deciding whether to submit the paper.
Here a bad paper is one that does not merit review.
Each author follows one of four fixed conditional strategies: \emph{Self-select} submits a good paper and withholds a bad one, \emph{Indiscriminate} submits both, \emph{Abstain} submits neither, and \emph{Perverse} submits only a bad paper.
These four strategies exhaust the deterministic rules that map a paper's quality to a submission decision, so the strategy set is complete rather than hand-picked \citep{garcia2025picking}.
AI enters the model through two levels of AI use, in writing and in reviewing.
The level of AI use in writing, $a \in [0,1]$, measures AI use in manuscript production.
Drafting costs nothing in the model, but preparing a draft for submission takes effort.
Without AI, an author's effort per round, $c_0$, prepares exactly one submission.
With probability $\gamma a$, writing-side AI yields a second draft of the same quality, which the author's strategy treats the same way.
The same effort then stretches over $1+\gamma a$ papers on average, so each submission costs $c(a)=c_0/(1+\gamma a)$ \citep{kusumegi2025scientific}.
Writing-side AI also degrades review accuracy, because AI-polished bad papers are harder to tell from good ones \citep{kusumegi2025scientific}, and this raises the rate $\lambda(a)=\lambda_0+\mu a$ at which a reviewed bad paper is accepted.
Here $\lambda_0$ is the baseline acceptance rate, and $\gamma\in[0,1]$ and $\mu\ge 0$ set how strongly AI raises output and degrades accuracy.
The level of AI use in reviewing, $\beta \in [0,1]$, raises review capacity from its level without AI, $\kappa_0$, to $\kappa(a,\beta)=\kappa_0(1+\beta a)$.
Capacity grows with $a$ as well as $\beta$ because we assume review-side AI draws on the same capability as writing-side AI, so review gains nothing from AI when $a=0$.
\Cref{fig:schematic} summarises the three effects.

\subsection{Review and publication}
\label{sec:review}

Every outcome in a round is sampled.
Of the $V$ submitted papers, a uniformly random subset of $\min(V,\kappa)$ receives a full review.
A reviewed bad paper passes with probability $\lambda(a)$, and a reviewed good paper with probability $1-\varepsilon$, where $\varepsilon$ is the rate at which a reviewed good paper is wrongly rejected.
A paper that overflows capacity receives only a cursory evaluation based on surface signals such as fluency and format, and is recommended for acceptance with probability $\theta$.
Because AI raises those signals in bad and good papers alike \citep{kusumegi2025scientific}, we expect a cursory evaluation to tell them apart poorly.
For our results, however, we need only the weaker assumption that a cursory evaluation is more lenient than full review towards bad papers, $\theta>\lambda(a)$ for every $a\in[0,1]$.
This condition gives review its value, because wider coverage deters bad submissions only while $\theta>\lambda(a)$.
As a reference value we set $\theta=\tfrac12$, which satisfies this assumption because $\lambda(a)\le\lambda(1)=0.3$.
Allowing good papers to have a separate cursory pass rate does not change any of the thresholds at the baseline calibration (\suppsec{app:theta}{S5}).
A venue has limited space, as a conference has a fixed programme, so a paper that passes still competes for one of $K$ places.
If more than $K$ papers pass, $K$ of them are drawn uniformly, and the author of each published paper receives a reward $r$.
An author's payoff in a round is its reward minus $c(a)$ for each paper it submits, since a withheld paper costs nothing, and its mean payoff $\bar\pi$ is the average over $m$ rounds.

We compare two review capacities, where $\kappa_0$ is the number of full reviews available without AI.
At the \emph{generous} capacity, $\kappa_0=2.2\,N\alpha$ is more than twice the number of good papers written without AI.
Review then covers every paper that a fully self-selecting population submits, at every $a$ and $\beta$, and the venue has room for every such paper that passes.
This capacity isolates the mechanism, because only review accuracy and submission cost decide when self-selection breaks.
At the baseline, $\kappa_0$ lies just above $\tfrac{25}{12}N\alpha$, the capacity beyond which the payoff to submitting bad papers is negative without AI even when every author submits them.
Collapse is therefore reversible at small $a$.
At the \emph{tight} capacity, $\kappa_0=N\alpha$ equals the number of good papers written without AI, so review exactly matches the submissions of a self-selecting population at $a=0$.
For $a>0$, review keeps up only while review-side AI raises capacity as fast as writing-side AI raises submissions ($\beta\ge\gamma$).
The tight capacity is closer than the generous capacity to conditions at a large machine-learning conference, where review is already strained \citep{zhang2022systemlevel,arbuzov2026iclr}.
We simulate the generous capacity, where the collapse threshold does not depend on $\beta$, and treat the tight capacity analytically and with an exactly solved finite population (\suppsec{app:fermi}{S4}).

\subsection{Selection}
\label{sec:selection}

Strategies spread by selection on realised payoffs.
We read reproduction as imitation, in which authors copy the strategies of peers with higher payoffs \citep{Weibull1995}.
In each generation of this Wright--Fisher process, $N$ offspring choose parents with probability proportional to the fitness $\exp(w\bar\pi)$, where $w$ is the intensity of selection, and each offspring adopts a uniformly random strategy with probability $u$.
We calibrate the intensity of selection so that differences in payoffs are the main driver of the evolutionary process (\suppsec{app:abm}{S1}).
\Cref{tab:params} lists our illustrative calibration.
We chose these values so that the payoff to submitting bad papers is negative without AI when authors self-select, and so that the collapse threshold falls in the middle of the range of writing-side AI.
The thresholds move when we vary each of five parameters in turn, but the qualitative results are robust to these changes (\suppsec{app:sensitivity}{S6}).

\begin{table}[t]
  \centering
  \caption{Baseline calibration and simulation settings.}
  \label{tab:params}
  \small
  \begin{tabular}{lll}
    \toprule
    Symbol & Meaning & Value \\
    \midrule
    $N$           & population size                      & $500$ \\
    $\alpha$      & probability a paper is good          & $0.3$ \\
    $r$           & reward for a publication             & $100$ \\
    $c_0$         & submission effort without AI         & $25$ \\
    $\lambda_0$   & baseline bad-paper pass rate         & $0.1$ \\
    $\mu$         & review-degradation slope             & $0.2$ \\
    $\gamma$      & AI output slope                      & $0.5$ \\
    $\varepsilon$ & good-paper rejection rate            & $0.05$ \\
    $\theta$      & cursory pass rate                    & $0.5$ \\
    $\kappa_0$    & capacity without AI, generous / tight & $2.2\,N\alpha$ / $N\alpha$ \\
    $K$           & most papers published per round     & $N/2$ \\
    \midrule
    $w$           & selection intensity                  & $0.002$ ($wc_0=0.05$) \\
    $u$           & mutation probability                 & $10^{-2}$ \\
    $m$           & rounds per generation                & $5$ \\
    $T$, $B$      & generations, burn-in                 & $3\times10^5$, $2\times10^4$ \\
    \bottomrule
  \end{tabular}
\end{table}

\section{Mathematical model}
\label{sec:analysis}

Here we show that the model can be analysed by understanding when a bad submission has positive expected payoff.
Population composition determines submission volume, which determines review coverage and pass rates.
These quantities determine publication probabilities and expected payoffs, which in turn determine evolutionary change.

\subsection{Payoffs}
\label{sec:reduction}

In the theoretical model it suffices to analyse interactions between Self-select and Indiscriminate.
Perverse and Abstain are both dominated.
Let $\pi_{\mathrm{good}}$ denote the expected net payoff from one good submission.
The payoff differences between strategies that treat bad papers identically are
\[
\pi_{\mathrm{Self\text{-}select}}-\pi_{\mathrm{Abstain}}
=\pi_{\mathrm{Indiscriminate}}-\pi_{\mathrm{Perverse}}
=\alpha(1+\gamma a)\pi_{\mathrm{good}}.
\]
Thus, whenever $\pi_{\mathrm{good}}>0$, Self-select does better than Abstain and Indiscriminate does better than Perverse.

Let $x$ be the share of Self-select, so $x=1$ is full self-selection and $x=0$ is indiscriminate submission.
We hold the level of AI use in reviewing, $\beta$, fixed and suppress it from the function arguments below.

The probability that a submitted bad paper is accepted for publication is $\rho(x,a)p_{\mathrm{bad}}(x,a)$, where $p_{\mathrm{bad}}$ is its probability of passing evaluation and $\rho$ is its probability of publication conditional on passing.
Its expected net payoff is therefore
\begin{equation}
\pi_{\mathrm{bad}}(x,a) \;=\; r\,\rho(x,a)\,p_{\mathrm{bad}}(x,a) \;-\; c(a).
\label{eq:pibad}
\end{equation}

The pass probability of a bad paper depends on whether it is reviewed:
\[
p_{\mathrm{bad}}(x,a)
=\eta(x,a)\lambda(a)+\bigl[1-\eta(x,a)\bigr]\theta,
\]
where $\eta(x,a)$ is the share of submissions reviewed, $\lambda(a)=\lambda_0+\mu a$ is the probability that a reviewed bad paper passes, and $\theta$ is the pass probability under cursory evaluation.
Review coverage is capacity relative to expected submission volume, $\eta(x,a)=\min\{1,\allowbreak\kappa(a,\beta)/V(x,a)\}$, where $V(x,a)=N\bigl[1-(1-\alpha)x\bigr](1+\gamma a)$.
Every author submits good papers, while only the share $1-x$ submits bad papers.

The other factor in the publication probability is the chance that a passing paper receives one of the $K$ available places, $\rho(x,a)=\min\!\left\{1,K/M(x,a)\right\}$, where $M(x,a)$ is the expected mass of passing papers.
A good paper passes with probability $p_{\mathrm{good}}(x,a)=\eta(x,a)(1-\varepsilon)+\bigl[1-\eta(x,a)\bigr]\theta$, so the expected passing mass is
\[
M(x,a)
=N(1+\gamma a)\Bigl[\alpha p_{\mathrm{good}}(x,a)
+(1-\alpha)(1-x)p_{\mathrm{bad}}(x,a)\Bigr].
\]
Full review coverage means $\eta(x,a)=1$, whereas publication of every passing paper means $\rho(x,a)=1$; neither condition implies the other.

The expected payoff from submitting one good paper is correspondingly $\pi_{\mathrm{good}}(x,a)=r\rho(x,a)p_{\mathrm{good}}(x,a)-c(a)$.

\subsection{Large-population dynamics}
\label{sec:dynamics}

Self-select and Indiscriminate submit the same good papers, but only Indiscriminate submits bad papers.
Their expected-payoff difference is therefore
\[
\pi_{\mathrm{Self\text{-}select}}-\pi_{\mathrm{Indiscriminate}}
=-(1-\alpha)(1+\gamma a)\pi_{\mathrm{bad}}(x,a).
\]
We approximate the expected-payoff dynamics of a large population with rare mutation by the replicator equation \citep{chalub2009discrete},
\begin{equation}
\dot{x} \;=\; -\,x(1-x)(1-\alpha)(1+\gamma a)\,\pi_{\mathrm{bad}}(x,a).
\label{eq:replicator}
\end{equation}
For $0<x<1$, self-selection declines when the payoff from a bad submission is positive and grows when it is negative.
The equilibria are $x=0$, $x=1$, and any interior state at which $\pi_{\mathrm{bad}}(x,a)=0$.
When $\pi_{\mathrm{bad}}(x,a)$ crosses zero once from positive to negative on $(0,1)$, the crossing is an unstable equilibrium $x^\dagger(a)$: states above it converge to $x=1$, while states below it converge to $x=0$.
These equilibria and their stability depend only on the sign of $\pi_{\mathrm{bad}}$, so the same stable states and thresholds arise under any dynamics in which the strategy with the higher expected payoff grows.

We call $x=1$ the self-selecting boundary.
Review coverage is complete there when $\eta(1,a)=1$, and every passing paper is published there when $\rho(1,a)=1$.
We reserve \emph{uncongested boundary} for the joint condition $\eta(1,a)=\rho(1,a)=1$ and call the boundary congested otherwise.
The self-selecting boundary is uncongested at the generous capacity for every $a$, but at the tight capacity review coverage is incomplete for every $a>0$ whenever $\beta<\gamma$, because submissions then grow faster than review capacity.
\begin{figure*}[t]
  \centering
  \includegraphics[width=\textwidth]{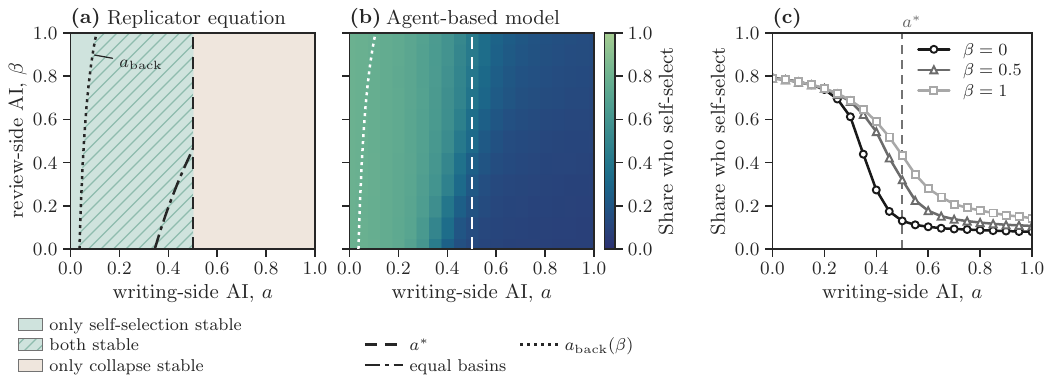}
  \caption{\textbf{The simulated population follows the analytic regions, and at the generous capacity review-side AI does not move the collapse threshold.}
  (a)~Dynamical regimes of the two-strategy replicator \cref{eq:replicator} at the generous capacity.
  Green marks where $x=1$ is stable and tan where only $x=0$ is; hatching marks the bistable window, which opens at the recovery threshold $a_{\mathrm{back}}(\beta)$ (dotted).
  Inside the window, the equal-basin line (dash-dot) separates where $x=1$ has the larger basin from where $x=0$ does.
  The collapse threshold is vertical at $a^\ast=\tfrac12$.
  (b)~Long-run time-averaged share of Self-select in the four-strategy agent-based model, the mean over three seeds per cell.
  The white lines are the analytic $a^\ast$ (dashed) and $a_{\mathrm{back}}(\beta)$ (dotted), drawn without fitting.
  (c)~Slices of panel~(b) at $\beta=0$, $0.5$ and $1$, with $a^\ast$ (dashed); the band of one standard deviation across seeds is mostly narrower than the line.}
  \Description{Three panels over writing-side and review-side AI: analytic regimes, simulated Self-select share, and slices.}
  \label{fig:plane}
\end{figure*}

\section{Results}
\label{sec:results}

The analysis of \cref{sec:analysis} gives the results below, and simulations of the agent-based model of \cref{sec:model} reproduce them.
In every simulation run, Abstain and Perverse together constitute a small minority on average over time, and \cref{fig:timeseries} shows them near zero in three representative runs.
Because Abstain and Perverse are dominated (\cref{sec:reduction}), we restrict attention to the contest between Self-select and Indiscriminate.

\subsection{Self-selection collapses once the payoff to bad submissions turns positive}
\label{sec:results-plane}

The self-selecting boundary $x=1$ is stable while $\pi_{\mathrm{bad}}(1,a)<0$, and loses stability at the smallest $a$ at which the payoff to a bad submission turns positive there.
We assume that capacity without AI covers the submissions of a self-selecting population, $\kappa_0\ge N\alpha$, and that the venue can publish those submissions even at $a=1$, $(1+\gamma)N\alpha\le K$.
At an uncongested boundary every submission is reviewed and every passing paper is published, so $\pi_{\mathrm{bad}}(1,a)=r\lambda(a)-c(a)$, and the payoff from a bad submission depends only on review accuracy and submission cost.
This payoff strictly increases in $a$ whenever $\mu>0$ or $\gamma>0$, because writing-side AI raises the pass rate $\lambda$ and lowers the cost $c$.
So where the boundary is uncongested at every $a$, the collapse threshold $a^\ast$ is the unique root, when one exists, of
\begin{equation}
r\,\lambda(a^\ast)=c(a^\ast),
\quad\text{or}\quad
r(\lambda_0+\mu a^\ast)(1+\gamma a^\ast)=c_0 .
\label{eq:astar}
\end{equation}
Neither review capacity $\kappa_0$ nor review-side AI $\beta$ enters \cref{eq:astar}, because both act only through coverage, which an uncongested boundary fixes at one (\suppprop{prop:astar}{S1}).
The argument uses only that $\lambda$ rises and $c$ falls with $a$ and that capacity enters only through review coverage, so other forms of $c$, $\lambda$, and $\kappa$ would move $a^\ast$ but not its uniqueness or its independence of $\beta$ and $\kappa_0$.
At the baseline, $a^\ast=\tfrac12$.
Without a rising pass rate ($\mu=0$), cheaper submission alone does not make the payoff to bad submissions positive at an uncongested self-selecting boundary for any $a\in[0,1]$.
Where review is uncongested, the loss of review accuracy is therefore necessary for collapse, and the fall in cost lowers the threshold from $a^\ast=\tfrac34$ with $\gamma=0$ to $a^\ast=\tfrac12$.

\Cref{fig:plane}(a) classifies the dynamics across both levels of AI use at the generous capacity, where review is uncongested at the self-selecting boundary, so the pure effect of $\beta$ is isolated.
Writing-side AI drives the community from the self-selecting region into indiscriminate submission, and the threshold is a vertical line independent of $\beta$.
Over almost the whole self-selecting side both equilibria are stable.
This is the bistable window $(a_{\mathrm{back}},a^\ast)$, where $a_{\mathrm{back}}$ is the recovery threshold below which collapse is unstable (\suppprop{prop:collapse}{S3}).
Review-side AI still matters, since it widens the region in which self-selection keeps the larger basin, so more starting states return to self-selection (\cref{fig:hysteresis}(b)).
At this capacity, though, it never moves the collapse threshold.

In the large-population limit at the tight capacity, review is congested at the self-selecting boundary, and review-side AI can move the threshold.
Raising $\beta$ lifts the collapse threshold from $a^\ast=\tfrac13$ at $\beta=0$ to $a^\ast=\tfrac12$, the root of \cref{eq:astar}, which the threshold reaches at $\beta=\gamma$ and does not pass (\cref{sec:results-coverage}; \cref{fig:hysteresis}(a); \suppsec{app:congestion}{S3}).
We call this upper limit on the collapse threshold the cap.

\subsection{Writing-side AI dissolves self-selection, with hysteresis}
\label{sec:results-collapse}

\begin{figure*}[t]
  \centering
  \includegraphics[width=\textwidth]{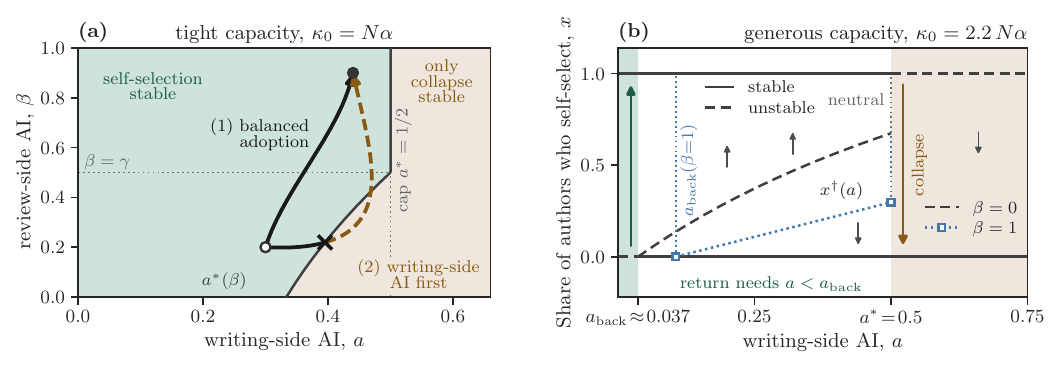}
  \caption{\textbf{Collapse is hard to reverse, so the order in which the two kinds of AI are adopted decides whether self-selection survives.}
  (a)~At the tight capacity the collapse threshold $a^\ast(\beta)$ rises with review-side AI, from $\tfrac13$ to a cap of $\tfrac12$ that it reaches at $\beta=\gamma$ (the cap and $\beta=\gamma$ are dotted).
  Two illustrative paths raise both levels of AI use from a common start (open circle) to a common end below the cap (filled circle).
  The threshold $a^\ast(\beta)$ is computed from the model.
  On path~(1) review-side AI keeps pace with writing-side AI, the threshold stays above $a$, and self-selection remains stable.
  On path~(2) writing-side AI is pushed first and crosses $a^\ast(\beta)$ (cross), so the community falls to $x=0$, which at this capacity resists invasion by Self-select at every $a$; the path is dashed after the crossing.
  (b)~Equilibria of the two-strategy replicator \cref{eq:replicator} at the generous capacity; solid lines are stable and dashed lines unstable, shading marks where only $x=1$ (green) or only $x=0$ (tan) is stable at $\beta=0$, and arrows show the direction of change.
  The critical mass $x^\dagger(a)$ separates the basins between $a_{\mathrm{back}}$ and $a^\ast$, and at $a^\ast$ every state above $x\approx0.67$ is neutral (dotted), because every submission is reviewed there.
  At $\beta=1$ (blue, dotted) the critical mass is lower, so self-selection has a larger basin, while $a^\ast$ stays at $\tfrac12$.
  A community that crosses $a^\ast$ falls to $x=0$, where reintroduced self-selectors grow only once $a$ falls below $a_{\mathrm{back}}$.}
  \Description{Left, two paths of rising AI use against the threshold curve; right, equilibria against writing-side AI.}
  \label{fig:hysteresis}
\end{figure*}

The unstable interior equilibrium $x^\dagger(a)$ of \cref{eq:replicator} is the critical mass: the share of authors who must withhold bad papers for self-selection to remain self-enforcing.
\Cref{fig:hysteresis}(b) traces it at the generous capacity.
Self-selection is globally stable until writing-side AI passes $a_{\mathrm{back}}$, and beyond that the norm holds only while the population stays inside its basin.
Writing-side AI raises the critical mass, but not all the way to one.
Once nearly all authors self-select, every submission is reviewed, so the payoff to bad submissions no longer depends on $x$ near $x=1$.
At the threshold $a^\ast$ of \cref{eq:astar}, the payoff to bad submissions is therefore zero at every $x$ where review is uncongested.
Just below $a^\ast$ the basin of self-selection still covers about a third of the state space, and at $a^\ast$ it vanishes at once rather than shrinking to zero.

Under \cref{eq:replicator}, the indiscriminate-submission state $x=0$ is stable when $\pi_{\mathrm{bad}}(0,a)>0$ and unstable when $\pi_{\mathrm{bad}}(0,a)<0$ (\suppprop{prop:collapse}{S3}).
Because $x=0$ is an equilibrium for every $a$, recovery means that a small share of self-selectors reintroduced at $x=0$ invades.
If $\pi_{\mathrm{bad}}(0,\cdot)$ is negative below a recovery threshold $a_{\mathrm{back}}<a^\ast$ and positive above it, both $x=0$ and $x=1$ are stable across the bistable window $(a_{\mathrm{back}},a^\ast)$.
Reintroduced self-selectors then grow only once writing-side AI falls below $a_{\mathrm{back}}$.
If $\pi_{\mathrm{bad}}(0,\cdot)$ is positive on all of $[0,1]$, both $x=0$ and $x=1$ are stable on $[0,a^\ast)$, and $x=0$ resists invasion by Self-select at every $a$.
At $x=0$ every author submits bad papers, so volume is maximal and coverage $\eta(0,a)<1$.
A share of submissions then overflows and receives only a cursory evaluation, which passes bad papers with probability $\theta>\lambda(a)$, and this overflow keeps $\pi_{\mathrm{bad}}(0,\cdot)$ positive except at small $a$.
At the baseline calibration and the generous capacity, $\pi_{\mathrm{bad}}(0,\cdot)$ has a unique root at both extremes of review-side AI; both recovery thresholds are very low, although review-side AI raises $a_{\mathrm{back}}$.
At the tight capacity it has no root because it remains strictly positive throughout $a,\beta\in[0,1]$, so after a crossing, self-selectors reintroduced at $x=0$ die out at every $a$.
If review-side AI instead raises capacity by a fixed factor, to $\kappa_0(1+\beta)$, rather than in proportion to writing-side AI, the cap and the results at the tight capacity are unchanged (\suppsec{app:collapse}{S2}).
Under this scaling, the bistable window closes only at the generous capacity and only once $\beta$ exceeds about $0.8$, because $a_{\mathrm{back}}$ then rises above $a^\ast$.
For $a$ between $a^\ast$ and $a_{\mathrm{back}}$, the population settles at an interior mixture of the two strategies.

Because collapse is hard to reverse (\suppprop{prop:collapse}{S3}), the order in which a community adopts the two kinds of AI decides whether self-selection survives.
\Cref{fig:hysteresis}(a) follows two paths along which a community at the tight capacity raises both levels of AI use from the same start to the same end, below the cap.
On path~(1) review-side AI rises alongside writing-side AI, so the threshold $a^\ast(\beta)$ stays above $a$ and self-selection remains stable.
On path~(2) writing-side AI is pushed first, the path crosses $a^\ast(\beta)$ (the cross in the figure), and the community falls to $x=0$.
Because $\pi_{\mathrm{bad}}(0,\cdot)$ stays positive, $x=0$ resists invasion by Self-select at every $a$, and the community remains collapsed at the same endpoint where path~(1) keeps self-selection.
Hysteresis and the cap both use the assumption $\theta>\lambda(a)$ of \cref{sec:review}, and at the baseline they need it only at the cap, $\theta>\lambda(\tfrac12)=0.2$.
At the tight capacity, collapse resists invasion at every $a$ once $\theta>0.31$.
For smaller $\theta$, self-selection erodes gradually and reversibly (\suppsec{app:theta}{S5}).

\begin{figure*}[t]
  \centering
  \includegraphics[width=\textwidth]{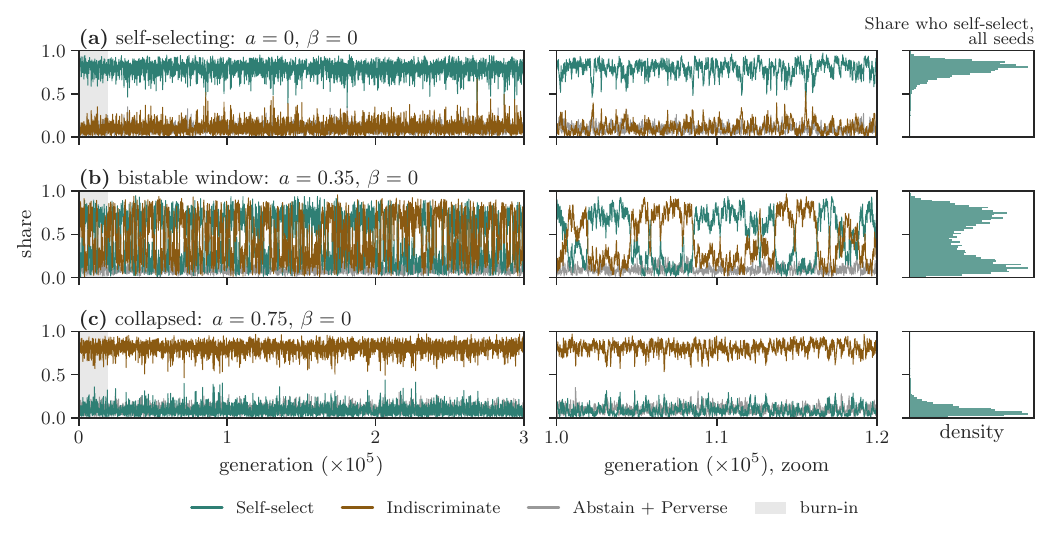}
  \caption{\textbf{Self-select holds below the bistable window, alternates with Indiscriminate inside it, and gives way to Indiscriminate above the window.}
  Agent-based model at $\beta=0$.
  Rows (a)--(c) are $a=0$, $0.35$ and $0.75$.
  Left: the full run of one seed, sampled every 100 generations; Abstain and Perverse are summed.
  Middle: generations $1.0$--$1.2\times10^5$, sampled every 10 generations.
  Right: post-burn-in Self-select share pooled over three seeds, which is bimodal only inside the window.
  The grey span is the burn-in, which the time averages exclude.}
  \Description{Time series of strategy shares at three values of writing-side AI, with histograms.}
  \label{fig:timeseries}
\end{figure*}

The agent-based model reproduces the collapse and the bistable window qualitatively (\cref{fig:plane}(b, c); \cref{fig:timeseries}).
Self-select holds a high plateau at low $a$ for every $\beta$, and Indiscriminate dominates at high $a$, and mutation, which keeps reintroducing every strategy, holds both plateaus away from zero and one.
Below the bistable window the simulated population stays self-selecting, and above $a^\ast$ it stays collapsed, with switching between basins rare in both regimes.
Inside the window, drift and mutation carry the population frequently between the two basins, and it spends comparable time in each.
Review-side AI makes the decline in the Self-select share with $a$ gentler and raises the share at $a=1$ from $0.08$ at $\beta=0$ to $0.14$ at $\beta=1$ (\cref{fig:plane}(c)), but it does not restore the norm.

\subsection{Added review capacity raises the threshold only up to the cap}
\label{sec:results-coverage}

The level of AI use in reviewing, $\beta$, enters the model only through capacity, and capacity only through coverage $\eta$, so $\beta$ never changes the pass rate $\lambda$ of a reviewed bad paper.
The most that extra capacity can do is ensure that every submission is reviewed, and the threshold then equals the cap $a^\ast_{\mathrm{u}}$, the root of \cref{eq:astar}.
Where review is congested, the overflow receives only a cursory evaluation, which passes bad papers with probability $\theta>\lambda(a)$, so the payoff to bad submissions is higher than under full review and the threshold lies below the cap.
This argument uses only three conditions: coverage cannot exceed one, a cursory evaluation passes bad papers more often than full review, and the venue has room for every paper that a self-selecting population submits.
The cap therefore holds for any rule by which capacity or review-side AI sets coverage.
Under the assumptions of \cref{sec:results-plane}, which both of our capacities satisfy, we prove that, for every $\beta$, the collapse threshold $a^\ast(\beta)$ is unique and satisfies $a^\ast\le a^\ast_{\mathrm{u}}=\tfrac12$, with equality exactly when review is uncongested at the self-selecting boundary at $a^\ast_{\mathrm{u}}$ (\suppprop{prop:cap}{S2}).
Self-selection is therefore unstable at every $a>a^\ast_{\mathrm{u}}$ whatever the value of $\beta$.
At the tight capacity the threshold reaches the cap at $\beta=\gamma$, once review capacity grows with writing-side AI as fast as submissions do.
At the generous capacity review is uncongested at the boundary for every $\beta$, so the threshold already equals the cap and $\beta$ cannot move it (\suppprop{prop:astar}{S1}).
In this model review-side AI acts only on coverage, which cannot exceed one, while writing-side AI both lowers the accuracy that review delivers, by raising $\lambda(a)$, and raises the accuracy needed to deter bad submissions, by lowering $c(a)$.

\subsection{Review-side AI must supply accuracy, not only throughput}
\label{sec:results-accuracy}

Review-side AI could also make review more accurate.
We compare the collapse threshold $a^\ast(\beta)$ at the tight capacity in three cases: throughput only (added capacity, as in \cref{sec:results-coverage}), accuracy only, and both combined.
In the accuracy cases, review-side AI at level $\beta$ shrinks the accuracy loss that writing-side AI causes by a factor $1-\beta$, so a reviewed bad paper passes with probability $\lambda_0+\mu a(1-\beta)$ in place of $\lambda(a)$.
It also lowers the rate at which a reviewed good paper is wrongly rejected, from $\varepsilon$ to $\varepsilon(1-\beta)$.
At $\beta=1$ a bad paper passes at its rate without AI, $\lambda_0$, and no good paper is wrongly rejected, which is the most favourable case for an accurate verifier.
In the accuracy-only case, capacity stays at $\kappa_0$.
In the combined case, one level $\beta$ sets both, raising capacity to $\kappa(a,\beta)$ and shrinking the accuracy loss by $1-\beta$.
With throughput only, review-side AI raises the collapse threshold from $a^\ast=\tfrac13$ up to the cap $a^\ast=\tfrac12$, and no further.
A maximally accurate review-side AI raises it to $a^\ast=0.6$, but self-selection still collapses within the modelled range.
In the combined case, the collapse threshold lies above $a=1$, the most writing-side AI the model allows, once $\beta>\tfrac23$.
Self-selection therefore survives at every level of writing-side AI only when the review-side AI that adds capacity also removes more than two-thirds of the accuracy loss.
Preventing collapse therefore requires accuracy as well as throughput.
A recurrent theme of recent work on the generation--verification gap is that review-side AI does not readily supply accuracy \citep{Song2025,Irving2018,Burns2023,Huang2024,Stechly2024,Patel2026,sharma2026llms}.
Whether review-side AI can close this gap is open, and in the model, whether self-selection survives depends on how much of the accuracy loss review-side AI removes.

\section{Discussion}
\label{sec:discussion}

The setting the model describes most closely is a large machine-learning conference \citep{zhang2022systemlevel}.
Submissions arrive at one deadline, each reviewer takes a limited load, and the programme accepts a limited number of papers, so total reviewer load sets the capacity $\kappa$, the share of papers that receive a full review is the coverage $\eta$, and the acceptance limit sets $K$ and hence the publication probability $\rho$.
Reciprocal reviewing ties the reviewer pool to the number of authors, but writing-side AI raises the number of papers each author submits, so coverage can still fall.
When reviewers carry more papers than they can review fully, the rest receive only a cursory evaluation, which passes bad and good papers alike with probability $\theta$.

Once the payoff to bad submissions turns positive and self-selection gives way, adding review capacity does little to restore it.
At the tight capacity the payoff to bad submissions is positive at $x=0$ for every $a$ and $\beta$, so the indiscriminate-submission state is stable (\suppprop{prop:collapse}{S3}).
At the generous capacity, review-side AI only slightly raises the recovery threshold $a_{\mathrm{back}}$ in a large population.
In the simulated population at the generous capacity, review-side AI makes the decline in self-selection gentler, but beyond $a^\ast$, where self-selection is unstable in the large-population limit, it raises the share that still self-selects only slightly.

We are not the first to see a collective-action problem in peer review, and the growth in submissions has been called a tragedy of the reviewer commons \citep{hochberg2009tragedy}.
A tragedy of the commons predicts steady erosion, however, and does not explain why self-selection held for decades.
In our model, congestion makes self-selection a coordination problem with two stable states over a range of writing-side AI.
In a large population the norm therefore persists until a shock such as cheap generation pushes authors past the collapse threshold, after which indiscriminate submission reinforces itself.

\citet{You2026verification} reach a related conclusion from the review side, arguing for the deployment of AI to expand verification bandwidth.
Our model agrees that added capacity helps wherever review is congested, and adds that its effect stops at the cap, which is set by how accurately review tells bad papers from good ones.
Capacity and accuracy are linked, because accurate review helps keep authors self-selecting and self-selection limits the volume of submissions that reviewers must handle.
The point of intervention is on the authorship side and before submission.
Because collapse can persist well below the threshold that caused it, what matters is keeping self-selection a best response, not processing more submissions once the social norm is gone.

The cost of rejection is already in the model, since each submission costs $c(a)$, which the author never recovers if the paper is rejected.
Reputational penalties for rejected work would add to that cost, mostly for bad papers, which are rejected far more often.
Unlike $c(a)$, such penalties need not shrink as writing-side AI spreads.
Policy should therefore keep submission costly relative to its reward, for example by holding authors accountable for what they submit and not only for what reviewers catch.
As an illustration, the computer-science category of arXiv took a step in this direction after generative AI made review articles and position papers fast to write, now hosting them only once a journal or conference has accepted them after peer review \citep{boboris2025arxiv}.
Where review is uncongested, AI that improves good work does not raise the collapse threshold, because that threshold (\cref{eq:astar}) depends only on how often review passes a bad paper and what submitting one costs.
Alternatives to traditional review change when and by whom work is evaluated, as in open review \citep{rosshellauer2017open} and review after publication \citep{eisen2020publish}.
However, because these alternatives still draw on limited attention from evaluators, we expect them to depend on self-selection as well.

The model characterises total review capacity, not how that capacity should be allocated across submissions, and triage is the natural next model.
In this model, the reliability of the published record depends more on the bad papers authors withhold than on how quickly submissions are reviewed.

  \bibliographystyle{plainnat}

\bibliography{refs}

  \appendix
  \crefalias{section}{appendix}
The seven sections specify the simulation and its calibration, consider review capacity independent of writing-side AI, derive the tight-capacity threshold, solve a finite two-strategy population exactly, test the assumptions about cursory evaluation, vary the parameters one at a time, and prove the analytical results.
They follow the same order as the corresponding arguments in the main text.

\section{Simulation details}
\label{app:abm}

\paragraph{One generation.}
Each round begins with one quality draw per author, good with probability $\alpha$, which applies to every paper that author produces in the round.
The author produces $1+\mathrm{Bernoulli}(\gamma a)$ papers, and the author's strategy determines whether all papers of the realised quality are submitted or withheld.
Each submitted paper costs $c(a)$, whereas each withheld paper costs nothing.
The submission pool has realised size $V$, and the integer review capacity is $\tilde\kappa=\lfloor\kappa(a,\beta)\rfloor+\mathrm{Bernoulli}(\kappa(a,\beta)-\lfloor\kappa(a,\beta)\rfloor)$.
This randomised rounding ensures that $\mathbb{E}[\tilde\kappa]=\kappa(a,\beta)$.
If $V\le\tilde\kappa$, every submission is reviewed; otherwise, a uniformly random subset of $\tilde\kappa$ submissions is reviewed and the remainder receives a cursory evaluation.
A reviewed good paper passes with probability $1-\varepsilon$, a reviewed bad paper with probability $\lambda(a)$, and a cursorily evaluated paper of either quality with probability $\theta$.
If $M\le K$ papers pass, all $M$ are published; if $M>K$, the venue publishes a uniformly random subset of $K$ passing papers.
Each publication carries a reward $r$.
We repeat these steps for $m$ rounds and assign each author their mean round payoff, where each round's payoff is total publication reward minus total submission cost.
Wright--Fisher reproduction then samples $N$ parents with probabilities proportional to $\exp(w\bar\pi)$, computed after subtracting the largest payoff for numerical stability.
Each offspring inherits its sampled parent's strategy unless mutation occurs with probability $u$, in which case the offspring draws uniformly from all four strategies, including the parental strategy.
Every run starts from a population whose strategies are drawn uniformly at random.
Random numbers come from the Xoshiro generator, and each run has a seed derived from a recorded master seed and the run's coordinates.

\paragraph{Tests.}
We test the payoff calculation, the review and publication branches, the evolutionary update, and reproducibility separately.
On a 165-point reference grid in $x$, $a$ and $\beta$, the expected per-author payoff gap between Indiscriminate and Self-select in the simulation's mean-field implementation agrees to within $10^{-6}$ with the Python value of $(1-\alpha)(1+\gamma a)\pi_{\mathrm{bad}}$.
On a $101\times101\times21$ grid over $(x,a,\beta)\in[0,1]^3$ at each review capacity, the expected payoff from a good submission is positive at every sampled point; its smallest sampled value is approximately $30.07$ at the generous capacity and $22.75$ at the tight capacity.
For $x,a\in\{0,\tfrac12,1\}$ and $\beta\in\{0,1\}$, simulated coverage, publication probability and the bad-paper pass rate converge to $\eta$, $\rho$ and $p_{\mathrm{bad}}$, respectively, as $N$ grows.
Between $N=500$ and $N=5000$, each discrepancy either shrinks at least fourfold or falls within its Monte Carlo error, as expected for an $O(1/N)$ finite-population discrepancy at the tested cells.
With $w=0$, the mean share of each strategy remains $\tfrac14$, as required by symmetric mutation and neutral parent sampling.
Repeating a run with the same seed reproduces its trajectory exactly.

\paragraph{Choice of selection intensity.}
Under exponential fitness, realised payoffs enter reproduction nonlinearly.
In the large-population approximation used for this calculation, a strategy's expected reproductive weight is $\mathbb{E}[\exp(w\bar\pi)]$ rather than $\exp(w\,\mathbb{E}[\bar\pi])$.
A bad submission carries a chance of the reward $r=100$ against a cost of order $c_0=25$.
Because exponential fitness is convex, this variance raises the expected reproductive weight of Indiscriminate relative to the expected-payoff calculation in the main text (\cref{sec:reduction}).
The resulting fitness premium grows with $w/m$ and vanishes as $w/m\to0$.
We account for this premium by computing the effective thresholds from the two strategies' expected exponential fitness.

At the generous capacity, with $\beta=0$ and $m=5$, increasing the selection intensity tenfold to $wc_0=0.5$ lowers the effective forward threshold associated with $a^\ast$ from the deterministic value $\tfrac12$ in \cref{prop:astar} to $0.39$.
The large-population approximation then keeps the indiscriminate-submission state stable at $a=0$, so removing writing-side AI does not restore self-selection.
At the setting used in the simulation, $wc_0=0.05$ with $m=5$, the premium lowers the effective forward and recovery thresholds by about $0.01$ at $\beta=0$.

A pilot sweep at $\beta=0$ over $wc_0\in\{0.01,0.02,0.05,0.1\}$, $u\in\{10^{-3},10^{-2}\}$ and $m\in\{1,5\}$ led us to use $wc_0=0.05$, $u=10^{-2}$ and $m=5$.
At $wc_0=0.01$ and at $wc_0=0.02$ with $u=10^{-2}$, drift and mutation flattened the mean Self-select share as a function of $a$.
At $wc_0=0.1$, selection instead kept most runs inside the bistable window in their starting basin, so a time average largely recorded the initial condition.
We classify a sampled state as lying in the Self-select or Indiscriminate basin when the corresponding share exceeds $0.6$.
Across the ten grid values satisfying $a_{\mathrm{back}}<a\le a^\ast$ and three seeds per value, 29 of 30 pilot runs crossed between these basins in traces sampled every 100 generations.
The time averages therefore capture movement between basins rather than only the initial condition.
We discard a burn-in of $2\times10^4$ generations.
Changing the burn-in from $5\times10^3$ to $10^5$ shifts the mean Self-select share by less than $0.02$ at every $a$.

\paragraph{Simulation grid.}
The grid takes $a\in\{0,0.05,\dots,1\}$ and $\beta\in\{0,0.1,\dots,1\}$, with three seeds per cell and $3\times10^5$ generations per run.
The standard deviation across seeds averages $0.004$ per cell and is at most about $0.02$.

\section{Review capacity independent of writing-side AI}
\label{app:collapse}

Suppose instead that review-side AI adds capacity independently of writing-side AI, so that $\kappa(\beta)=\kappa_0(1+\beta)$.
The cap and the tight-capacity threshold remain, while recovery at the generous capacity changes qualitatively.
The cap of \cref{prop:cap} does not involve capacity and remains $a^\ast_{\mathrm{u}}=\tfrac12$.
At the tight capacity, review-side AI still raises the collapse threshold from $\tfrac13$ to $\tfrac12$ and no further, although it reaches the cap at the smaller value $\beta=\gamma/2$.
The collapsed state remains stable for every $a$ and $\beta$ under the tight capacity.

Recovery changes at the generous capacity.
After the community has collapsed, extra capacity at low $a$ lowers the payoff to bad submissions, so the root $a_{\mathrm{back}}$ of $\pi_{\mathrm{bad}}(0,\cdot)$ rises to approximately $0.60$ at $\beta=1$.
Once $\beta$ exceeds about $0.8$, $a_{\mathrm{back}}>a^\ast$ and the usual bistable interval disappears.
For $a\in(a^\ast,a_{\mathrm{back}})$, the payoff to bad submissions is positive when self-selectors are common and negative when they are rare.
Neither boundary state is stable, and the population settles at the stable interior mixture where $\pi_{\mathrm{bad}}(x,a)=0$.

\section{The tight-capacity threshold}
\label{app:congestion}

At the tight capacity $\kappa_0=N\alpha$, the self-selecting boundary $x=1$ is congested whenever $a>0$ and $\beta<\gamma$.
There the submission volume is $V(1,a)=N\alpha(1+\gamma a)$ while capacity is $\kappa(a,\beta)=N\alpha(1+\beta a)$, so coverage is
\begin{equation}
\eta(1,a)=\min\!\Big(1,\ \frac{1+\beta a}{1+\gamma a}\Big),
\label{eq:eta-tight}
\end{equation}
which is below one exactly when $a>0$ and $\beta<\gamma$.
While the boundary is congested, a share $1-\eta$ of submissions overflows and receives only a cursory evaluation, which passes bad papers with probability $\theta=\tfrac12>\lambda(a)$.
A bad paper therefore passes with probability $p_{\mathrm{bad}}(1,a)=\eta\lambda(a)+(1-\eta)\theta$.
Since the venue publishes every passing paper at this boundary, $\rho(1,a)=1$, and the threshold $a^\ast(\beta)$ solves $r\,p_{\mathrm{bad}}(1,a^\ast)=c(a^\ast)$.
Raising $\beta$ increases $\eta$ towards one.
At $\beta=\gamma$, coverage reaches one, overflow disappears, and the threshold reaches the cap $a^\ast=\tfrac12$.
The threshold curve $a^\ast(\beta)$ rises from $a^\ast=\tfrac13$ at $\beta=0$ to the cap $\tfrac12$, which no review-side AI can exceed (\cref{prop:cap}).
\Cref{fig:hysteresis}(a) compares two paths of increasing AI use and shows that their order determines whether the path crosses this moving threshold.

\section{An exact finite two-strategy population}
\label{app:fermi}

We compute the exact stationary distribution of a finite population containing only Self-select and Indiscriminate as a check on the simulation \citep{hindersin2019computation}.
This restriction tests whether realised payoffs or the two additional strategies are needed for self-selection to decline before $a^\ast$.
In this section only, $N$, $u$ and $w$ denote the population size, per-step mutation probability and selection intensity of this finite-population process, instead of the simulation settings in \cref{tab:params}.
Let $k\in\{0,\dots,N\}$ be the number of self-selectors.
Let $\Delta_k=-(1-\alpha)\,\pi_{\mathrm{bad}}(k/N,a)$ be the payoff advantage of self-selection when $k$ authors self-select.
We omit the factor $1+\gamma a$ in \cref{eq:replicator} because it multiplies every payoff gap at a fixed $a$ and can be absorbed into the normalisation of $w$ below.

At each step, we choose one focal author uniformly.
With probability $u$, the focal author adopts a strategy drawn uniformly from Self-select and Indiscriminate.
Otherwise, the focal author chooses a different author uniformly and copies that author's strategy with probability $\phi(z)=1/(1+e^{-z})$, where $z$ is $w$ times the chosen author's payoff advantage.
If copying does not occur, the focal author retains its current strategy.
The transition probabilities from $k$ to $k+1$ and from $k$ to $k-1$ are, respectively,
\begin{gather*}
T^{+}(k)=\frac{N-k}{N}\Bigl[\frac{u}{2}+(1-u)\frac{k}{N-1}\,\phi(w\Delta_k)\Bigr],
\\
T^{-}(k)=\frac{k}{N}\Bigl[\frac{u}{2}+(1-u)\frac{N-k}{N-1}\,\phi(-w\Delta_k)\Bigr].
\end{gather*}

Mutation makes this birth--death chain irreducible.
Every finite irreducible birth--death chain satisfies detailed balance, so its unique stationary probability of exactly $k$ self-selectors has the product form
\begin{equation}
P(k)\;\propto\;\prod_{j=1}^{k}\frac{T^{+}(j-1)}{T^{-}(j)}.
\label{eq:fermi}
\end{equation}
We evaluate this product in logarithms because its terms span many orders of magnitude.
From the normalised probabilities, we compute the exact stationary mean $\langle x\rangle=\sum_{k=0}^{N}(k/N)P(k)$.
This quantity has no Monte Carlo error, including inside the bistable window.

\begin{figure}[t]
  \centering
  \includegraphics[width=\suppfigwidth]{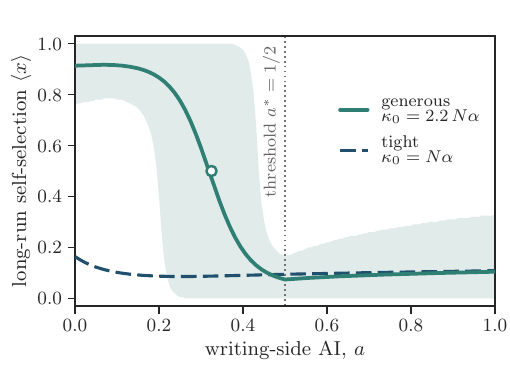}
  \caption{\textbf{An exactly solved finite population also abandons self-selection before $a^\ast$.}
  Long-run share of self-selectors $\langle x\rangle$ among 200 authors restricted to Self-select and Indiscriminate at $\beta=0$, computed exactly as the stationary mean of a birth--death chain.
  At the generous capacity (solid) the population drops below $\langle x\rangle=\tfrac12$ (open circle) before the collapse threshold $a^\ast=\tfrac12$ (dotted).
  At the tight capacity (dashed) it has already collapsed at $a=0$.
  The band spans the 10th--90th percentiles of the stationary distribution at the generous capacity.}
  \label{fig:fermi}
\end{figure}

We use $N=200$, $u=10^{-3}$ and $w=0.017/\bar{g}(a)$, where $\bar{g}(a)$ is the arithmetic mean of $|\Delta|$ at 201 equally spaced values of $x$ from $0$ to $1$.
This normalisation fixes $w\bar g(a)$, so the strength of selection relative to the typical payoff difference is comparable across $a$.
At the generous capacity and $\beta=0$, the exact stationary mean in \cref{fig:fermi} falls below one half before the large-population collapse threshold $a^\ast$.
The simulation exhibits the same early loss of self-selection.
A finite population with mutation leaves the self-selecting state once its basin becomes small; the basin need not disappear.
At the tight capacity the population has already collapsed at $a=0$, because self-selection has the smaller basin there.

\section{The cursory pass rate \texorpdfstring{$\theta$}{theta}}
\label{app:theta}

The share $1-\eta$ of submissions that are not reviewed receives a cursory evaluation, which passes any submission with probability $\theta$; the main text sets $\theta=\tfrac12$.
The qualitative divide occurs at $\theta=0.2$.
Above this value, overload can produce distinct collapse and recovery thresholds; below it, self-selection erodes gradually and reversibly.
The recovery threshold depends on how review quality degrades under congestion.

\paragraph{Constant cursory pass rate.}
Since $\partial p_{\mathrm{bad}}/\partial\eta=\lambda(a)-\theta$, wider coverage deters bad submissions only while $\theta>\lambda(a)$.
At the baseline calibration, the bistable window in \cref{prop:collapse} exists in every row of \cref{tab:theta} exactly when $\theta>\lambda(\tfrac12)=0.2$, the reviewed pass rate of bad papers at the cap.
At $\theta=0.2$, coverage no longer changes the bad-paper pass rate at the cap, so the window closes.
Below $\theta=0.2$, self-selection erodes gradually and reversibly.
Overflow then deters bad submissions: at the tight capacity, the collapse threshold is $0.75$ at $\beta=0$ and falls to $\tfrac12$ at $\beta=1$.
The cap result in the main text thus requires $\theta>0.2$.

A venue that rejects every paper it cannot review has $\theta=0$.
At the deterministic attractor, however, the venue rejects up to almost half of all good papers.

\begin{supptable}
  \centering
  \caption{Critical values of $\theta$ and the resulting thresholds in $a$ at the baseline calibration.
  Bistability and stability of $x=0$ for every $a$ hold above their reported boundaries.
  A dash means that $x=0$ is stable for every $a$, so there is no recovery threshold.}
  \label{tab:theta}
  \begin{tabular}{llcccccc}
    \toprule
    & & \multicolumn{2}{c}{critical $\theta$} & \multicolumn{2}{c}{$\theta=0.5$} & \multicolumn{2}{c}{$a^\ast$ at} \\
    \cmidrule(lr){3-4}\cmidrule(lr){5-6}\cmidrule(lr){7-8}
    capacity & $\beta$ & bistability & $x=0$ stable for all $a$ & $a^\ast$ & $a_{\mathrm{back}}$ & $\theta=0$ & $\theta=0.1$ \\
    \midrule
    generous & 0 & $0.2$ & $0.5412$ & $0.5$ & $0.037$ & $0.5$ & $0.5$ \\
    generous & 1 & $0.2$ & $0.5412$ & $0.5$ & $0.11$  & $0.5$ & $0.5$ \\
    tight    & 0 & $0.2$ & $0.3143$ & $1/3$ & --      & $0.75$ & $0.60$ \\
    tight    & 1 & $0.2$ & $0.3143$ & $0.5$ & --      & $0.5$ & $0.5$ \\
    \bottomrule
  \end{tabular}
\end{supptable}

\paragraph{Alternative degradation under congestion.}
We replace the weight $\eta$ on each reviewed pass rate with $\eta^q$, allowing $q\in\{\tfrac12,1,2\}$ to vary separately for bad and good papers.
Larger values of the bad-paper exponent move its pass rate towards $\theta$ more quickly as coverage falls.
We also model review as a signal-detection process whose noise grows as $\eta^{-\ell}$, with $\ell\in\{\tfrac12,1\}$, and whose criterion moves both pass rates towards $\theta$ as coverage falls.
For $\theta=\tfrac12$, the generous capacity and $\beta=0$, the left edge of the bistable set ranges from $0$ to approximately $0.28$ across these rules.
Under the power rule with bad-paper exponent $q=2$, the collapsed state is already stable at $a=0$, so no recovery threshold exists on $[0,1]$.
Signal-detection noise with exponent $\ell=\tfrac12$ gives the other endpoint, $a_{\mathrm{back}}\approx0.275$.
Among rules with a positive recovery threshold, $a_{\mathrm{back}}$ is lower when the bad-paper pass rate approaches $\theta$ more quickly as coverage falls.
Review-side AI raises $a_{\mathrm{back}}$ whenever it is positive.
Every rule has a bistable window, but the rule determines its left edge and, at the tight capacity with $\beta=0$, its right edge.

\paragraph{Different rates for good and bad papers.}
We also allow good papers to have a distinct cursory pass rate $\theta_{\mathrm{good}}\in[0,1]$, while retaining $\theta=\tfrac12$ for bad papers.
Across the four baseline cases in \cref{tab:theta}, varying $\theta_{\mathrm{good}}$ changes neither $a^\ast$ nor $a_{\mathrm{back}}$.
It also leaves unchanged the value of $\theta$ above which $x=0$ is stable for every $a$.

\paragraph{A cursory pass rate that rises with writing-side AI.}
Writing-side AI may improve the apparent quality of papers under cursory evaluation, so $\theta$ may rise with $a$.
We represent this possibility as $\theta(a)=\tfrac12+\nu a$, with $\nu\in[0,0.5]$.
At the generous capacity, $a^\ast$ remains $\tfrac12$ while $a_{\mathrm{back}}$ falls, widening the bistable window.
At the tight capacity with $\beta=0$, increasing $\nu$ to $0.4$ lowers $a^\ast$ from $\tfrac13$ to $0.295$, while $x=0$ remains stable for every $a$.
With $\beta=1$, $a^\ast$ remains at $\tfrac12$.

Across these specifications, overflow creates a bistable window when it makes bad papers easier to pass.
How review degrades, and how $\theta$ changes with $a$, determine the positions of $a_{\mathrm{back}}$ and, under tight capacity, $a^\ast$.

\section{Parameter sensitivity}
\label{app:sensitivity}

We vary five parameters in turn around their baseline values, $c_0/r$, $\alpha$, $\lambda_0$, $\mu$ and $\gamma$, with the others at baseline ($\theta$ is treated in \cref{app:theta}).
This gives nineteen parameter values, each at both capacities and at $\beta=0$ and $\beta=1$.
The share of good papers stays at or below $\tfrac13$, so that at $\gamma\le\tfrac12$ the venue can publish every paper a self-selecting population submits, as the propositions of \cref{app:proofs} assume.
At larger $\gamma$ the venue fills only once $a$ exceeds $(1/(2\alpha)-1)/\gamma$, which lies above every collapse threshold in the table.
The thresholds move with the parameters, but the qualitative results stay the same (\cref{tab:sensitivity}).
The cap of \cref{prop:cap} holds in every setting.
At the generous capacity the collapse threshold equals the cap $a^\ast_{\mathrm{u}}$ at both values of $\beta$, and at the tight capacity it lies below the cap at $\beta=0$ and reaches it at $\beta=1$.
At the tight capacity the collapsed state is stable at every $a$ in all 38 settings, so self-selection never returns.
At the generous capacity a bistable window with a recovery threshold exists in 27 of the 38 settings.
In 10, $x=0$ is stable at every $a$, so both states are stable below $a^\ast$ and collapse never reverses.
These are the settings in which submission is cheap ($c_0/r\le0.2$), good papers are fewer ($\alpha\le0.25$), or review passes bad papers often ($\lambda_0=0.15$), so that the payoff to bad submissions is positive at $x=0$ even without AI.
Fewer good papers lower the generous capacity $2.2N\alpha$ relative to the submissions of an indiscriminate population.
In the remaining setting, $c_0/r=0.35$ with $\beta=1$, submission is costly enough that $x=0$ is unstable at every $a$, and past $a^\ast$ the population settles at an interior mixture.

\begin{supptable}
  \centering
  \caption{Thresholds as each parameter varies around its baseline value (bold), with the others at baseline.
  At the generous capacity the collapse threshold $a^\ast$ is the same at $\beta=0$ and $\beta=1$.
  For $a_{\mathrm{back}}$, a dash means that $x=0$ is stable at every $a$, and $>1$ means that it is unstable at every $a$.
  At the tight capacity $x=0$ is stable at every $a$ in every row.}
  \label{tab:sensitivity}
\begin{tabular}{llccccc}
  \toprule
  & & \multicolumn{3}{c}{generous} & \multicolumn{2}{c}{tight} \\
  \cmidrule(lr){3-5}\cmidrule(lr){6-7}
  parameter & value & $a^\ast$ & $a_{\mathrm{back}}$, $\beta=0$ & $a_{\mathrm{back}}$, $\beta=1$ & $a^\ast$, $\beta=0$ & $a^\ast$, $\beta=1$ \\
  \midrule
    $c_0/r$ & $0.15$ & $0.186$ & -- & -- & $0.111$ & $0.186$ \\
     & $0.2$ & $0.351$ & -- & -- & $0.222$ & $0.351$ \\
     & $\mathbf{0.25}$ & $0.500$ & $0.037$ & $0.106$ & $0.333$ & $0.500$ \\
     & $0.3$ & $0.637$ & $0.168$ & $0.549$ & $0.444$ & $0.637$ \\
     & $0.35$ & $0.766$ & $0.330$ & $>1$ & $0.556$ & $0.766$ \\
    \midrule
    $\alpha$ & $0.2$ & $0.500$ & -- & -- & $0.333$ & $0.500$ \\
     & $0.25$ & $0.500$ & -- & -- & $0.333$ & $0.500$ \\
     & $\mathbf{0.3}$ & $0.500$ & $0.037$ & $0.106$ & $0.333$ & $0.500$ \\
     & $\tfrac13$ & $0.500$ & $0.109$ & $0.303$ & $0.333$ & $0.500$ \\
    \midrule
    $\lambda_0$ & $0.05$ & $0.682$ & $0.123$ & $0.356$ & $0.444$ & $0.682$ \\
     & $\mathbf{0.1}$ & $0.500$ & $0.037$ & $0.106$ & $0.333$ & $0.500$ \\
     & $0.15$ & $0.325$ & -- & -- & $0.222$ & $0.325$ \\
    \midrule
    $\mu$ & $0.1$ & $0.791$ & $0.044$ & $0.212$ & $0.429$ & $0.791$ \\
     & $\mathbf{0.2}$ & $0.500$ & $0.037$ & $0.106$ & $0.333$ & $0.500$ \\
     & $0.3$ & $0.370$ & $0.031$ & $0.071$ & $0.273$ & $0.370$ \\
    \midrule
    $\gamma$ & $0.25$ & $0.589$ & $0.054$ & $0.353$ & $0.462$ & $0.589$ \\
     & $\mathbf{0.5}$ & $0.500$ & $0.037$ & $0.106$ & $0.333$ & $0.500$ \\
     & $0.75$ & $0.440$ & $0.028$ & $0.056$ & $0.261$ & $0.440$ \\
     & $1$ & $0.396$ & $0.022$ & $0.038$ & $0.214$ & $0.396$ \\
  \bottomrule
\end{tabular}

\end{supptable}

\section{Proofs}
\label{app:proofs}

\begin{proposition}[Collapse threshold at an uncongested boundary]
\label{prop:astar}
Suppose $\mu>0$ or $\gamma>0$, and that the self-selecting boundary is uncongested, $\eta(1,a)=\rho(1,a)=1$, for every $a\in[0,1]$.
Then $\pi_{\mathrm{bad}}(1,\cdot)$ is strictly increasing, so the collapse threshold $a^\ast$ defined by $\pi_{\mathrm{bad}}(1,a^\ast)=0$ is unique when it exists, and it solves \cref{eq:astar}.
The threshold depends on neither the level of AI use in reviewing, $\beta$, nor the capacity $\kappa_0$.
\end{proposition}

\begin{proof}
At an uncongested self-selecting boundary $\eta=\rho=1$, so $p_{\mathrm{bad}}(1,a)=\lambda(a)$ and $\pi_{\mathrm{bad}}(1,a)=r\lambda(a)-c(a)=r(\lambda_0+\mu a)-c_0/(1+\gamma a)$.
Both $r\lambda(a)$ and $-c(a)$ are nondecreasing in $a$, and at least one is strictly increasing because $\mu>0$ or $\gamma>0$, so $\pi_{\mathrm{bad}}(1,\cdot)$ is strictly increasing and its root is unique.
Setting it to zero and clearing the denominator gives \cref{eq:astar}, the quadratic $r\mu\gamma\,a^2+r(\mu+\lambda_0\gamma)\,a+(r\lambda_0-c_0)=0$.
Neither $\kappa_0$ nor $\beta$ appears, because they enter only through coverage $\eta$, which an uncongested boundary fixes at one.
\end{proof}

\begin{proposition}[A cap on review-side AI]
\label{prop:cap}
Suppose $\mu>0$ or $\gamma>0$, that capacity without AI covers the submissions of a self-selecting population, $\kappa_0\ge N\alpha$, and that the venue can publish them, $(1+\gamma)N\alpha\le K$.
Let $a^\ast_{\mathrm{u}}$ solve \cref{eq:astar}, with $0<a^\ast_{\mathrm{u}}<1$.
Then for every $\beta\in[0,1]$ the payoff $\pi_{\mathrm{bad}}(1,\cdot)$ is strictly increasing, and its root $a^\ast(\beta)$ satisfies $a^\ast\le a^\ast_{\mathrm{u}}$.
Equality holds if and only if review is uncongested at the self-selecting boundary when $a=a^\ast_{\mathrm{u}}$, that is, $\kappa(a^\ast_{\mathrm{u}},\beta)\ge N\alpha(1+\gamma a^\ast_{\mathrm{u}})$.
At the tight capacity $\kappa_0=N\alpha$ this holds if and only if $\beta\ge\gamma$.
\end{proposition}

\begin{proof}
At $x=1$ only good papers are submitted, so $M(1,a)\le(1+\gamma)N\alpha\le K$ and $\rho(1,a)=1$.
Hence $\pi_{\mathrm{bad}}(1,a)=r\,p_{\mathrm{bad}}(1,a)-c(a)$, where $p_{\mathrm{bad}}(1,a)=\theta-\eta(1,a)\big(\theta-\lambda(a)\big)$ and $\eta(1,a)=\min\!\big(1,\ \kappa_0(1+\beta a)/(N\alpha(1+\gamma a))\big)$.
If $\beta\ge\gamma$, the ratio inside the minimum is at least $\kappa_0/(N\alpha)\ge1$, so $\eta(1,\cdot)=1$ and \cref{prop:astar} gives $a^\ast=a^\ast_{\mathrm{u}}$.
If $\beta<\gamma$, the ratio decreases in $a$, so $\eta(1,\cdot)$ is nonincreasing.
By the assumption $\theta>\lambda(a)$ of \cref{sec:review}, the factor $\theta-\lambda(a)$ is positive and nonincreasing, so $\eta(1,a)\big(\theta-\lambda(a)\big)$ is nonincreasing and $p_{\mathrm{bad}}(1,\cdot)$ is nondecreasing.
Because $\gamma>\beta\ge0$, the cost $c$ strictly decreases, so $\pi_{\mathrm{bad}}(1,\cdot)$ strictly increases.
The same assumption gives $p_{\mathrm{bad}}(1,a)\ge\lambda(a)$, with equality exactly where $\eta(1,a)=1$, so $\pi_{\mathrm{bad}}(1,a)\ge r\lambda(a)-c(a)$.
Because $r\lambda(a)-c(a)$ increases and vanishes at $a^\ast_{\mathrm{u}}>0$, it is negative at $a=0$, where coverage is one because $\kappa_0\ge N\alpha$, so $\pi_{\mathrm{bad}}(1,0)=r\lambda_0-c_0<0$.
At $a^\ast_{\mathrm{u}}$ the bound gives $\pi_{\mathrm{bad}}(1,a^\ast_{\mathrm{u}})\ge0$, so the root $a^\ast$ exists, is unique, and satisfies $a^\ast\le a^\ast_{\mathrm{u}}$.
If $\eta(1,a^\ast_{\mathrm{u}})=1$, then $\pi_{\mathrm{bad}}(1,a^\ast_{\mathrm{u}})=0$ and $a^\ast=a^\ast_{\mathrm{u}}$.
Otherwise $\pi_{\mathrm{bad}}(1,a^\ast_{\mathrm{u}})=r\big(1-\eta(1,a^\ast_{\mathrm{u}})\big)\big(\theta-\lambda(a^\ast_{\mathrm{u}})\big)>0$, and $a^\ast<a^\ast_{\mathrm{u}}$.
At $\kappa_0=N\alpha$, coverage at $a^\ast_{\mathrm{u}}$ is one exactly when $1+\beta a^\ast_{\mathrm{u}}\ge1+\gamma a^\ast_{\mathrm{u}}$, that is, when $\beta\ge\gamma$.
\end{proof}

\begin{proposition}[Stability of collapse, and the bistable window]
\label{prop:collapse}
Suppose $\mu>0$ or $\gamma>0$, that capacity without AI covers the submissions of a self-selecting population, $\kappa_0\ge N\alpha$, that the venue can publish them, $(1+\gamma)N\alpha\le K$, and that the root of \cref{eq:astar} lies in $(0,1)$.
Under \cref{eq:replicator} the indiscriminate-submission state $x=0$ is stable if $\pi_{\mathrm{bad}}(0,a)>0$ and unstable if $\pi_{\mathrm{bad}}(0,a)<0$.
If $\pi_{\mathrm{bad}}(0,\cdot)$ is negative below a recovery threshold $a_{\mathrm{back}}<a^\ast$ and positive above it, then $x=0$ and $x=1$ are both stable across the bistable window $(a_{\mathrm{back}},a^\ast)$, and a small share of self-selectors introduced at $x=0$ grows only once writing-side AI falls below $a_{\mathrm{back}}$.
If $\pi_{\mathrm{bad}}(0,\cdot)$ is positive on all of $[0,1]$, both are stable on $[0,a^\ast)$ and $x=0$ resists invasion by Self-select at every $a$.
\end{proposition}

\begin{proof}
Write \cref{eq:replicator} as $\dot{x}=-(1-\alpha)(1+\gamma a)\,x\,h(x)$ with $h(x)=(1-x)\,\pi_{\mathrm{bad}}(x,a)$, which is continuous on $[0,1]$ because $V$ and $M$ never vanish.
Since $h(0)=\pi_{\mathrm{bad}}(0,a)$, for small $x>0$ the sign of $\dot{x}$ is that of $-\pi_{\mathrm{bad}}(0,a)$, so $x=0$ is stable when $\pi_{\mathrm{bad}}(0,a)>0$ and unstable when $\pi_{\mathrm{bad}}(0,a)<0$.
By \cref{prop:cap}, $\pi_{\mathrm{bad}}(1,a)<0$ for $a<a^\ast$, so $x=1$ is stable there, and both boundaries are therefore stable on the window.
Because $x=0$ is an equilibrium for every $a$, recovery means that a small share of self-selectors introduced at $x=0$ grows.
That share shrinks while $\pi_{\mathrm{bad}}(0,a)>0$ and grows once $\pi_{\mathrm{bad}}(0,a)<0$, which happens only below $a_{\mathrm{back}}$, and at no $a$ if $\pi_{\mathrm{bad}}(0,\cdot)$ is positive on all of $[0,1]$.
\end{proof}

\end{document}